%% file: main_sections.tex
\documentclass[letterpaper]{article} % DO NOT CHANGE THIS
\usepackage{aaai2027}  % DO NOT CHANGE THIS
\nocopyright
\usepackage[hyphens]{url}  % DO NOT CHANGE THIS
\usepackage{graphicx} % DO NOT CHANGE THIS
\usepackage{natbib}  % DO NOT CHANGE THIS AND DO NOT ADD ANY OPTIONS TO IT
\usepackage{caption} % DO NOT CHANGE THIS AND DO NOT ADD ANY OPTIONS TO IT
\usepackage{algorithm}
\usepackage{algorithmic}

\usepackage{newfloat}
\usepackage{listings}
\DeclareCaptionStyle{ruled}{labelfont=normalfont,labelsep=colon,strut=off} % DO NOT CHANGE THIS
\floatstyle{ruled}
\newfloat{listing}{tb}{lst}{}
\floatname{listing}{Listing}

\usepackage{booktabs}

\title{MARCO: Multi-Agent Research-and-Coding for Algorithm Optimization\\using External Knowledge}
\author{
    Sandeep Nishad\textsuperscript{\rm 1},
    Venkatraman Ramakrishna\textsuperscript{\rm 1},
    Akshar Kaul\textsuperscript{\rm 1},
    Jayant Kalagnanam\textsuperscript{\rm 2},
    Andrea Giovannini\textsuperscript{\rm 3}
}
\affiliations{
    \textsuperscript{\rm 1}IBM Research, India\\
    \textsuperscript{\rm 2}IBM Research, Yorktown Heights, NY, USA\\
    \textsuperscript{\rm 3}IBM Research, Zurich, Switzerland\\
    \texttt{sandeep.nishad1@ibm.com, vramakr2@in.ibm.com, akshar.kaul@in.ibm.com,}\\
    \texttt{jayant@us.ibm.com, agv@zurich.ibm.com}
}

\begin{document}

\maketitle

\begin{abstract}
We propose MARCO, a methodology for multi-agent-driven algorithm optimization that explicitly separates the research phase---literature survey and design of proposal alternatives via the agent's web-search and document-reading tools---from the coding phase---implement, benchmark, and reason about the result. The system comprises 4 agents: research, coding, evaluator and a reviewer agent. This contrasts with evolutionary code-search systems such as AlphaEvolve and its open-source counterparts OpenEvolve, SimpleTES and SkyDiscover AdaEvolve and EvoX, which couple the same language model directly to a program mutator. We instantiate the methodology on the GPU optimization of LZ4 lossless compression, starting from the upstream open-source CPU reference and targeting the closed-source nvCOMP-LZ4 codec as baseline. Driven by Claude Opus-4.8 through Claude Code, we report two generated GPU kernels that exceed nvCOMP by $2\times$ (compress) and $2.06-5.36\times$ (decompress) in geometric mean across 42 datasets.
\end{abstract}

\input{introduction}
\input{related_works}

\input{method}
\input{case_study}
\input{experiments}
\input{conclusion}

% \input{acknowledgement}

% References
\bibliography{aaai2027}
\clearpage
\input{appendix_section}


\end{document}

%% file: introduction.tex
\section{Introduction}
\label{sec:introduction}

Frontier large language models (LLMs) today are exhibiting a level of performance that makes it feasible to automate the discovery and optimization of algorithms, which is perhaps the most fundamental quest in computer science. Traditionally, algorithm discovery or optimization would require "a prolonged process of ideation, exploration, backtracking on unpromising hypotheses, experimentation, and validation", as aptly characterized by Novikov et al~\cite{alphaevolve}. But recent research and practice has revealed that substantial portions of this process can be automated using modern LLMs~\cite{alphaevolve, funsearch, skydiscover, simpletes}. Several coding agents exist that can produce optimized or even novel code from initial seed code ("code" being a formal representation of "algorithm") through multi-stage iterations and evolutions. In parallel, releases of new models with inbuilt thinking and chain-of-thought prompting, coupled with agentic assistants, e.g. Opus-4.8/Claude-Code, GPT-5.5-Pro/Codex, Gemini-3.1-Pro/Gemini-CLI, that provide access to tools or MCP servers like web search, have proven to be discovery/optimization agents in themselves. As examples, frontier models have recently been used to crack longstanding open Erdős problems, producing novel proofs that human experts then verified and refined~\cite{sciam-primitive, sciam-unitdistance}. This raises the question: \textit{do evolutionary coding agents offer meaningful advantages over direct usage of frontier LLM-backed agentic assistants}?

\begin{figure}[t]
    \centering
    \includegraphics[trim={0.7cm 0.17cm 0.1cm 0.1cm},clip,width=0.75\linewidth]{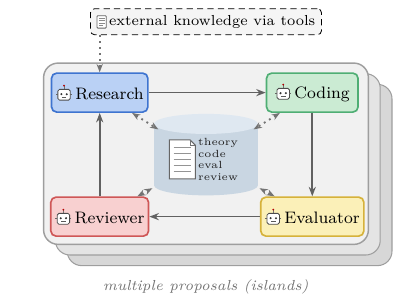}
    \caption{MARCO: algorithm optimization cycle.}
    \label{fig:cycle}
  \end{figure}

The question is not a purely academic one. Evolutionary coding agents have provided remarkable results that in an earlier era would have required a lot of manual effort and experimentation. But even these require non-trivial effort to bootstrap and configure for a given challenge and incur some cost. Their parameters, including the ideal prompt, need to be carefully selected, and tuned through trial-and-error. Different backend LLMs, and perhaps a mix of LLMs, need to be experimented with to achieve desired results. Carefully designed and validated evaluation logic coupled with benchmarks needs to be provided before a run. And last but not the least, evolutionary coding agent runs can take a long time to terminate, running over many iterations and consuming a lot of tokens as multiple LLM calls must be made at each iteration with ever-increasing prompt sizes. Instead, if we can use a frontier model directly via its agentic assistant and achieve our goal purely through prompting, we can achieve a higher level of automation and ease of use compared to the evolutionary agents. We investigate this directly: do LLM-backed-agentic-assistant driven runs (Claude Code, Codex) produce outputs at least as good as those from evolutionary coding agents like AlphaEvolve, SkyDiscover, and SimpleTES while remaining agnostic to the problem? Further, we wanted to identify standard templates or procedures for the direct usage (i.e., prompting) of LLMs.
%\textcolor{red}{Lastly, we wanted to characterize the nature of improvements produced by the two different methodologies so we can identify whether combinations of these could yield the best possible results.} 
%But it is not clear what tool, or combination of tools, one ought to pick for an algorithm discovery or optimization challenge. This is the question we seek to answer using a case study and rigorous experimentation. %But what is the best way to utilize the combination of tools at our disposal? 

To carry out our investigation, we need to pick one or more use cases. A literature survey shows that systems for algorithm discovery and optimization are validated empirically, not theoretically, against selected examples; their efficacy rests on model quality, prompt quality, sound evaluation logic, and iterative refinement, all of which are invariant to the choice of problem. Therefore, a template that lets direct prompting beat evolutionary agents on one emblematic use case should extend to others. Under this assumption, we wanted to pick an algorithm that has evolved over decades through the traditional method of exploration, ideation, and validation, and so offering no low-hanging fruit, while remaining highly relevant today. The algorithm we selected was LZ4 data compression and decompression~\cite{lz4}, targeted primarily at optimizing data-transfer throughput in GPU kernels~\cite{nvcomp-blog}.

% Need to reword following
Our contributions in this paper are as follows:
\begin{itemize}
    \item \textbf{MARCO: A multi-agent research and coding method for algorithm optimization}: a method that separates the \emph{research} phase from \emph{coding}. Fig~\ref{fig:cycle} shows the high level iterative flow of our method. The four agents work in cycle to generate theory, code, evaluate and review. The agents used here will have access to tools or MCP servers to get external knowledge.
    \item An end-to-end realization of the methodology on the optimization of LZ4 lossless compression for data transfers in NVIDIA GPUs, producing three structurally distinct implementations that exceed the closed-source nvCOMP~LZ4 baseline~\cite{nvcomp} by 2$\times$ in compression and 2.06--5.36$\times$ in decompression in geometric mean across 42 benchmark datasets.
\end{itemize}

We present related works in Sec~\ref{sec:related-work}, then explain our methodology in Sec~\ref{sec:method}. We do a case study of GPU LZ4 compression algorithm as a problem statement for algorithm optimization in Sec~\ref{sec:case-study}, followed by experiments in Sec~\ref{sec:experiments}, and finally conclude in Sec~\ref{sec:conclusion}.

%% file: related_works.tex
\section{Related Work}
\label{sec:related-work}

\paragraph{LLM-driven evolutionary code search:}
The most common approach for algorithm discovery is island-based population evolution~\cite{islands1, islands2} using one LLM as a ``mutator'', which updates parent code (\emph{code mutation}) for optimization, benchmarks it and feeds the result back to LLM to generate next mutation, while aiming to diversify population using multiple islands. FunSearch~\cite{funsearch}, AlphaEvolve~\cite{alphaevolve}, AdaEvolve~\cite{adaevolve}, EvoX~\cite{evox} and SimpleTES~\cite{simpletes} are some of the latest work in this area. Rather than mutating code, we apply mutation and crossover in a tool-grounded research and design phase. Our work is not another harness or hyperparameter of evolutionary search, but a different paradigm for structured discovery using a research--code--evaluate--review cycle rather than search via stochastic code mutations.

\paragraph{LLM based GPU-kernel optimization:}
The strategy used in the QiMeng-Kernel~\cite{qimeng-kernel} decouples ``macro-thinking'' --- using RL to train a lightweight LLM to select optimization strategies --- from ``micro-coding'' that implements them, while our approach treats LLM as a black box (no finetuning). Another system evolves GPU kernels with an island based MAP-Elites~\cite{mapelites} archive, mutating candidate kernels through an LLM guided by hardware-aware feedback and meta-evolved prompts~\cite{hwaware-evo}. We reuse islands but seed each from a research-phase proposal, so search starts from grounded hypotheses. A recent multi-agent system~\cite{astra} optimizes CUDA kernels through a plan, code, test, and profile loop, but evolves a single kernel rather than an island based population. Other works generate or optimize CUDA kernels through reinforcement learning~\cite{cudal1,cudaagent}, autonomous and multi-agent pipelines~\cite{kernelfalcon,kernelskill}, and hardware-aware prompting~\cite{cudallm,autokernelgen}; none grounds design in a literature-driven research phase.

While separating research from coding is not new in this domain, no prior works have used tool-grounded agents for the research phase (for literature survey, web search or document reading). Our Research Agent seeds islands with theory grounded proposals rather than mutated code, enabling innovative and novel improvements over state-of-the-art (SOTA) algorithms. Our Review Agent prunes ideas by reasoning rather than empirical metrics alone. It guides the Research Agent to specific bottlenecks and gaps for next iteration. These LLM-mutator search methods are also constrained by the LLM's context-window limit on code size, while an agentic assistant is designed to overcome that.

%% file: method.tex
\section{Method: Multi-Agent Research and Coding}
\label{sec:method}

Our method was inspired by the conjecture that LLMs ought to be used for different purposes at different stages of the algorithm discovery and optimization process. This conjecture in turn was the result of observing how evolutionary coding agents operate: i.e., portions of a codebase get incrementally modified to optimize the objective function given by the provided evaluation function. Anecdotally, outputs are better than the initial code but often not by much; novel improvements are rare, and searches often plateau out or go down wrong trails (experimental results shown in Sec~\ref{sec:exp-results})
%The core contribution of our method is that we 
Through testing and experimentation, we identified a promising method that only required an LLM-backed agentic assistant (e.g., Opus 4.8 with Claude Code). We call this method \emph{MARCO}. It separates the research phase (survey + theory generation) from the coding phase, and supplements these with evaluation and review phases, coordinated through four specialized agents: \emph{Research}, \emph{Coding}, \emph{Evaluator}, and \emph{Reviewer}. Because these agents run through an agentic assistant (instead of directly prompting LLMs), they can use tools, letting the Research Agent stay aware of SOTA algorithms and generate proposals that genuinely improve on them, and apply optimization techniques drawn from the latest literature. We detail the design principles behind this separation in Sec.~\ref{sec:method-principles} and each agent's role in Sec.~\ref{sec:method-roles}. We refer to iterations and versions ($v_1$--$v_M$) interchangeably.

\subsection{Design Principles}
\label{sec:method-principles}
\begin{itemize}
  \item \textbf{Problem-agnostic separation of concerns.}
        Separating knowledge acquisition and design from implementation, evaluation, and review ensures that the Research Agent is focused on generating hypotheses or ideas that may or may not work, which simplifies the algorithm generation compared to the LLM-as-mutator approach in AlphaEvolve~\cite{alphaevolve}, SimpleTES~\cite{simpletes}, and SkyDiscover~\cite{skydiscover}, where the LLM assumes the burden of a complex task in its entirety, generating code that is an optimized version of previous code.
  \item \textbf{Tool-grounded research.}
        The Research Agent can use tools like web search, document reading or literature survey exposed via built-in and MCP-server integrations, to get updated knowledge of the domain, without needing to finetune the LLM for the domain, unlike the ``macro-thinking'' proposed in \citet{qimeng-kernel}.
  \item \textbf{Combinatorial idea exploration.}
        Because optimization ideas need not compose additively --- combinations may synergize or interfere --- the best-performing combination cannot be predicted from the single-idea results alone. Each version therefore implements and evaluates all non-empty combinations of the iteration's top-$k$ ideas and retains the empirically strongest.
  \item \textbf{Traceable rationale and provenance.} Every design decision is
        written to an artifact: the Research Agent produces \texttt{theory.md}, the
        Evaluator \texttt{evaluation.md}, and the Reviewer \texttt{review.md}. Each
        version directory is self-contained and frozen once its successor is
        created, so the lineage forms a traceable chain back to the proposal, measurement, and review that produced it, and
        every version stays independently reproducible. A mutation loop cannot give
        this: a diff records what changed, not why.
  \item \textbf{Structured branch pruning.}
        Low yield ideas/branches are retired by explicit, reasoned decisions from the Reviewer and Research Agents rather than by population attrition, so every pruning is justified and recorded. Because the Research Agent may draw on any idea from any prior proposal or iteration, retired branches are not lost: ideas that underperformed or needed refinement remain available for revival in later versions.
\end{itemize}

\subsection{Agent Roles}
\label{sec:method-roles}
\begin{table}[t]
    \centering
    \footnotesize
    \begin{tabular}{@{}p{0.15\linewidth}p{0.36\linewidth}p{0.34\linewidth}@{}}
        \toprule
        \textbf{Agent} & \textbf{Consumes} & \textbf{Produces} \\
        \midrule
        Research  & previous \texttt{review.md}, existing versions, web/literature
                & \texttt{proposals.md}, \texttt{theory.md}, chosen base $v_K$ \\
        Coding    & \texttt{theory.md}, base version $v_K$
                & candidates $b_c$: $b_1\dots b_7$ (v1: one impl.) \\
        Evaluator & candidates $b_1\dots b_7$, evaluation harness that gives metrics $\mu_i^{c}$
                & \texttt{evaluation.md}, selected $v_M$ (delegates build/correctness repair to Coding) \\
        Reviewer  & \texttt{theory.md}, \texttt{evaluation.md}, candidate code $b_1\dots b_7$
                & \texttt{review.md}: predicted vs.\ measured, originality (1--5), code bottlenecks \\
        \bottomrule 
        \end{tabular} 
        \caption{The four agents and their artifact interface. Each agent records
             its findings in files that later agents read, keeping
             design, implementation, evaluation, and review as distinct
             responsibilities and leaving a traceable record behind every version.}
        \label{tab:agent-roles}
\end{table}

\begin{figure*}[t]
  \centering
  \begin{minipage}[b]{0.56\textwidth}
    \centering
    \includegraphics[width=\textwidth]{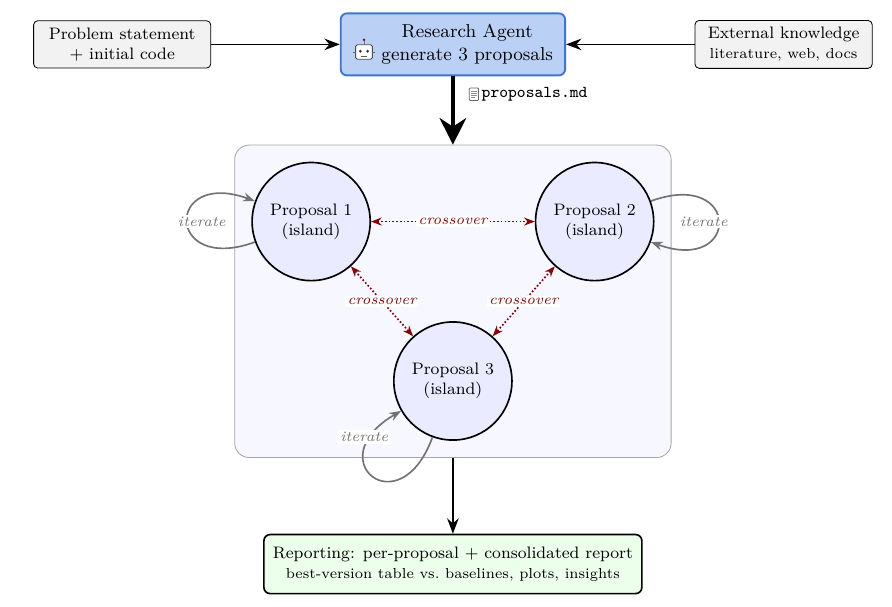}\\[2pt]
    {\footnotesize (a) Island-model workflow}
  \end{minipage}\hfill
  \begin{minipage}[b]{0.40\textwidth}
    \centering
    \includegraphics[width=\textwidth]{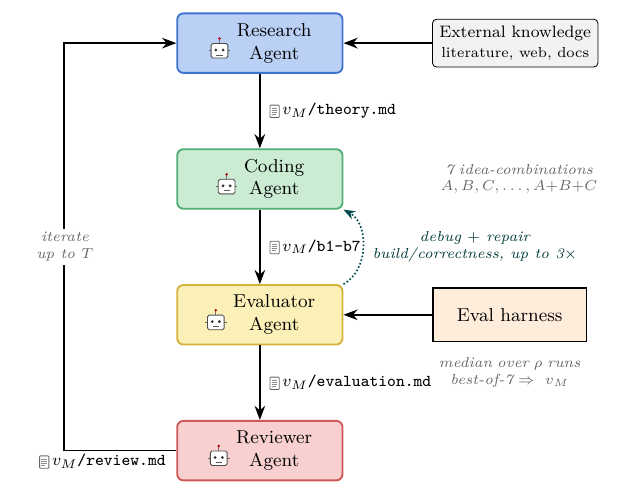}\\[2pt]
    {\footnotesize (b) One refinement iteration}
  \end{minipage}
  \caption{MARCO methodology. \textbf{(a)} The problem statement, initial code, and tool-grounded external knowledge feed the Research Agent, which emits three competing proposals (\texttt{proposals.md}) that seed a population of islands, refined independently  (\emph{iterate}) and exchanging ideas across islands and versions (\emph{crossover}). \textbf{(b)} One refinement iteration (Algorithm~\ref{alg:iteration}): the Research, Coding, Evaluator, and Reviewer Agents pass work through immutable files, with the Evaluator delegating repairs back to the Coding Agent (\emph{dotted})}
  \label{fig:autoresearch}
\end{figure*}

\paragraph{Research Agent} does deep research using external knowledge such as SOTA literature gathered via tools and generates three fundamentally different proposals, pragmatic $\rightarrow$ innovative, where at least one proposal is ambitious. These are similar to multiple islands in population based evolutionary search, but here they are differentiated by theory via proposals (Fig.~\ref{fig:autoresearch}a). In the iterative loop, based on previous reviews and codes, it generates the top three ideas for the next version and names an explicit base version $v_K$ to build on (\emph{research mutation}), which enables discarding bad lineages. It can also take ideas from other proposals (islands) to generate the next theory (\emph{research crossover}). Even in this case, access to tools lets the agent search for works that aid optimization or overcome the specific blockers that caused promising ideas to be pruned earlier. It writes initial proposals to \texttt{proposals.md} and theory for iterations $M>1$ in \texttt{theory.md}.

\paragraph{Coding Agent} implements the Research Agent's designs, decoupling implementation from ideation, unlike the LLM-as-mutator approach, which generates one better code from a parent. Once a research proposal or theory is generated, it is easy for Coding Agent to just focus on implementation based on theory rather than optimizing and coding at the same time. For the initial proposal it produces a single implementation $v_1$; from $v_2$ onward it implements all seven combinations of this proposal's iteration $M$'s top three ideas $\{A,B,C\}$: $\{A, B, C, A{+}B, A{+}C, B{+}C, A{+}B{+}C\}$ indexed $c = 1,\dots,7$ as candidates $b_c$: $b_1,\dots,b_7$, each built on the $v_K$ given by the Research Agent.

\paragraph{Evaluator Agent} compiles the seven candidates, verifies correctness, and benchmarks those that pass. Each benchmark is repeated $\rho$ times and the median taken to suppress hardware noise. Let $\mu_i^{c}(r)$ be the $i^{th}$ benchmark metric of $b_c$ on repetition $r$. The Evaluator selects $v_M$ by:

\begin{equation}
    v_M = \mathrm{arg\,max}_{\,b_c\,:\,1 \le c \le 7}\;
          \mathop{\mathrm{Agg}}\limits_{i}\!\Big(
            \mathrm{median}_{\,r=1}^{\,\rho}\, \mu_i^{c}(r)
          \Big),
    \label{eq:eval-select}
\end{equation}

where the problem-specific $\mathrm{Agg}$ reduces the per-metric medians to a scalar. The Evaluator logs the selection and all seven results in \texttt{evaluation.md}. Build or correctness failures are delegated back to the Coding Agent with the failure logs for up to three retries rather than triggering a fresh research--coding iteration or discarding the idea, so an implementation bug is never scored as an idea failing. Candidates still failing after the retries are also documented.

\paragraph{Reviewer Agent} acts as a critic. It consumes \texttt{theory.md}, \texttt{evaluation.md}, and the seven generated codes, and writes \texttt{review.md}. It rates each idea's originality on a 1--5 scale (minor tweak to substantial innovation), which motivates the Research Agent toward ideas that are both novel and effective. It also contrasts predicted against measured gains, reporting gaps or regressions with their likely causes, the winner's strengths and weaknesses, the performance bottlenecks it finds in the code, and flags any promising rejected ideas for future iterations.

\subsection{Algorithm Steps}
\label{sec:method-loop}

Each proposal $N$ has its own working directory: $proposal_N$, and within each proposal, each version $v_M$ (iteration $M$) has its own working directory to write generated theory, codes, evaluation results, and reviews. Figure~\ref{fig:autoresearch} visualizes the steps of our methodology explained below:

\begin{enumerate}
    \item Research Agent reads problem statement, initial code, and then uses external knowledge gathered via tools. It then generates 3 proposals, first being pragmatic to last being highly innovative and ambitious and writes them to \texttt{proposals.md}.
    \item Loop for $T$ times, $v_1$--$v_T$: For iteration $M$, repeat following steps for each proposal $N$, in $proposal_N$ directory. (The steps for $v_2$--$v_T$ iterations are detailed in Alg.~\ref{alg:iteration} and visualized in Fig~\ref{fig:autoresearch}b.)
    \begin{itemize}
        \item Coding Agent: For $M=1$ implements $v_1$ based on the proposal $N$; else generates 7 candidate codes $v_M$/$b_1$--$b_7$ for the 7 combinations of 3 ideas. We use $b_c$ as the directory name where codebase for $c^{th}$ candidate lies.
        \item Evaluator Agent evaluates: $v_1$ if $M=1$, else $v_M$/$b_1$--$b_7$ and writes results to $v_M$\texttt{/evaluation.md}. Delegates any code with build or correctness failure back to Coding Agent to debug, max up to 3 times.
        \item Reviewer Agent reads $v_M$\texttt{/evaluation.md}, $v_M$\texttt{/theory.md} or \texttt{proposals.md} (for $M=1$), and $v_M$/$b_1$--$b_7$, and generates its critic review in $v_M$\texttt{/review.md}.
        \item Once $v_M$ is complete for every proposal, the Research Agent reads $v_M$\texttt{/review.md} together with the code and reviews of all earlier iterations, selects the base version $v_K \in \mathcal{V}$ to build on, and writes the top three ideas for the next iteration to $v_{M+1}$'s \texttt{theory.md}. It may crossover ideas from other proposals or earlier iterations, including ones that did not work, keeping diversity across lineages instead of just refining one.
    \end{itemize}
    \item \textbf{Reporting:} A per-proposal report records every idea generated, even pruned ones, and the path that led to the best version, along with their results. A final consolidated PDF report then collects the theory of each proposal through its best version, tabulates its results per proposal against the baselines, and adds comparison plots and analysis.
    
\end{enumerate}

\begin{algorithm}[t]
    \caption{One version-refinement iteration (Fig~\ref{fig:autoresearch}b): producing version $v_M$ and its
         review $R_M$ (proposal $N$)}
    \label{alg:iteration}
    \begin{algorithmic}[1]
        \REQUIRE $R_{M-1}$, existing versions $\mathcal{V}$
        \STATE $(\mathcal{I}, v_K) \gets \textsc{Research}(R_{M-1}, \mathcal{V})$
        \FOR{$c = 1$ to $7$}
            \STATE $b_c \gets \textsc{Code}(\mathcal{I}, v_K, c)$
            \STATE $b_c \gets \textsc{BuildVerify}(b_c)$ \COMMENT{compile $+$ correctness; on failure, up to 3 repair retries delegated to Coding}
            \STATE $s_c \gets \mathop{\mathrm{Agg}}\limits_{i}\!\Big(\mathrm{median}_{\,r=1}^{\,\rho}\, \mu_i^{c}(r)\Big)$
        \ENDFOR
        \STATE $\mathcal{E} \gets \{(b_c, s_c) : \,1 \le c \le 7\}$ 
        \STATE $v_M \gets \mathrm{arg\,max}_{\,b_c\,}s_c$
        \STATE $R_{M} \gets \textsc{Review}(\mathcal{I}, \mathcal{E})$ \COMMENT{originality 1--5; predicted vs.\ measured; code bottlenecks}
        \RETURN $v_M,\ R_{M}$
    \end{algorithmic}
\end{algorithm}

%% file: case_study.tex
\section{Case Study: GPU LZ4 Compression}
\label{sec:case-study}

LZ4~\cite{lz4} is a high-throughput, lossless byte-level compression
algorithm in the LZ77 family. It encodes the input as a stream of tokens, each a run of literal bytes followed by a back-reference (an offset and a match length) into the already-decoded output. Because the algorithm is lossless, the metrics we sought to optimize were compression and decompression throughput and compression ratio. The application we targeted was GPU-to-GPU data transfer~\cite{nvcomp-blog}, which is bottlenecked by the speed and bandwidth of the interconnect (e.g., PCIe). Here, it's typically faster to compress data before a transfer and decompress after. Current state of the art is nvCOMP's LZ4, NVIDIA's vendor-tuned GPU version~\cite{nvcomp}.

\paragraph{Problem Statement:}
Our goal is to surpass nvCOMP's LZ4 GPU compression and decompression throughput. Compression ratio is reported but is not a constraint, so a kernel may trade ratio for throughput. Let $\mathcal{D}$ be the dataset suite and $k$ a candidate kernel. For a dataset $i$, all throughputs are taken as the median over $\rho$ runs: $T^{\mathrm{c}}_{k}(i)$, $T^{\mathrm{d}}_{k}(i)$ for $k$ and $T^{\mathrm{c}}_{\mathrm{nv}}(i)$, $T^{\mathrm{d}}_{\mathrm{nv}}(i)$ for nvCOMP (compression and decompression, respectively). The compression and decompression speedups, $c_\times(k)$ and $d_\times(k)$, are the geometric means of the per-dataset throughput ratios,

\[
  c_\times(k) = \Bigl(\prod_{i\in\mathcal{D}} \frac{T^{\mathrm{c}}_{k}(i)}{T^{\mathrm{c}}_{\mathrm{nv}}(i)}\Bigr)^{\!1/|\mathcal{D}|},\,
  d_\times(k) = \Bigl(\prod_{i\in\mathcal{D}} \frac{T^{\mathrm{d}}_{k}(i)}{T^{\mathrm{d}}_{\mathrm{nv}}(i)}\Bigr)^{\!1/|\mathcal{D}|}, 
\]

and the objective is their geometric mean,

\begin{equation}
    \max_{k}\; S(k) \;=\; \sqrt{c_\times(k)\cdot d_\times(k)}\,.
    \label{eq:objective}
\end{equation}

The kernel $k$ should pass correctness verification, else $S(k)=0$ is given.

\paragraph{Initial Code:}
Since nvCOMP library is closed source, we take an open source implementation of LZ4~\cite{lz4}, naively port it for GPU using \texttt{\_\_device\_\_} and \texttt{\_\_global\_\_} specifiers, and created gpu API functions (the evolution shouldn't modify their signatures): \texttt{LZ4\_compress\_gpu}, \texttt{LZ4\_decompress\_gpu}, and \texttt{LZ4\_compressBound}, that launch the existing API \texttt{LZ4\_compress\_default}, \texttt{LZ4\_decompress\_safe} and \texttt{LZ4\_compressBound} on a single GPU thread. This is to use this as a working initial code for the algorithm optimization problem. The initial code itself runs at roughly $0.001\times$ nvCOMP's throughput.

\subsection{Algorithms Discovered}
\label{sec:cs-algos}

All discovered kernels using our method, replace the single-threaded seed with the same structure: the input is split into independent 64\,KiB chunks, one warp processes each chunk, and the 32 lanes in a warp copy literals and matches together with vectorised \texttt{uint4} loads. The output stays valid standard LZ4, so each kernel is a drop-in. On top of this the proposals produced two designs. Proposal 2 reached almost the same design as Proposal 1, so we describe the other two.

\paragraph{Kernel 1 (Proposal 1).} This kernel ($K1$) design speeds up the decoder without changing the token stream, so the compression ratio is preserved. Lane 0 reads a batch of tokens into a shared-memory descriptor array, and the 32 lanes then copy the literals and matches of that batch together. On the compress side the shared-memory hash table is made smaller to raise occupancy. The kernel is faster than nvCOMP on both compression and decompression with no loss in ratio.

\paragraph{Kernel 2 (Proposal 3).} This kernel ($K2$) design keeps the same decoder but changes the token stream at compress time with a minimum match length that depends on match distance: short matches at far offsets are dropped and written as literals. This gives longer, literal-heavy runs that the warp copies at full bandwidth, so decompression is much faster, at the cost of compression ratio on token-dense data. The distance-based minimum match came from the Research Agent's literature survey and not from mutating the previous version, which is the kind of change a plain mutation loop is unlikely to find. There is no ratio constraint in the problem, only exact round-trips, so this trade is allowed.

\subsection{Outcome}
Both kernels exceed the closed source nvCOMP-LZ4 baseline with full table in Sec~\ref{sec:exp-results}. Kernel 1 beats nvCOMP at no compression ratio cost, while Kernel 2 trades ratio for peak throughput (a Pareto pair). Kernel 2 was rated highly innovative ($4/5$) by Review Agent which means there are no similar existing works and is evidence that our methodology is doing actual research design not mutation.

%% file: experiments.tex
\section{Experiments}
\label{sec:experiments}

We ran MARCO on LZ4 compression using Claude Code. We prompted Claude Code with a complete set of instructions for tackling an algorithm: agent roles, problem statement, constraints, baseline, and evaluation harness usage. Claude Code spawns sub-agents, each serving a different purpose as defined in Section~\ref{sec:method-roles}, to generate kernels (see Section~\ref{sec:cs-algos}) and select the top two candidates on the basis of performance. To compare with state-of-the-art evolutionary search methods (that do not need LLM finetuning), we also ran: OpenEvolve~\cite{openevolve} (an open source implementation of AlphaEvolve~\cite{alphaevolve}), AdaEvolve and EvoX search methods from SkyDiscover~\cite{skydiscover}, and SimpleTES~\cite{simpletes} on this LZ4 compression optimization problem. For a fair comparison, we used the two fixed set of prompts $P1$ and $P2$ (Table~\ref{tab:results}) with all four search methods, where $P2$ just adds over $P1$: ``to avoid overfitting to evaluation metric and generalize for larger datasets''. The prompt $P3$ used with MARCO had  instructions on agent roles and method steps and fewer problem solving instructions compared to $P1$ and $P2$. We wanted to determine how well MARCO perform with minimal instructions. (Exact prompt details are included in the code supplement.) We compared all methods using the datasets and metrics defined below.

\subsection{Datasets}
\label{sec:datasets}
For evaluation and benchmarking we collected a total of 42 datasets, covering all types and sizes of datasets of different sizes:
\begin{itemize}
    \item \textbf{Synthetic bytes}: ZEROS (string of zeros), REPETITIVE (a repeated string), RANDOM (pseudorandom string), and MIXED, an equal sized concatenation of the other three. This covers corner cases of data.
    \item \textbf{Floating point}: 33 datasets aggregated and distributed by FCBench~\cite{fcbench}. A comprehensive benchmark for floating point, common in compression literature.
    \item \textbf{Integer}: MORTGAGE\_COL0\_LONG~\cite{fannie-mae}
          (int64) and USCENSUS\_COL8\_INT32~\cite{us-census-acs}.
    \item \textbf{String}: MORTGAGE\_COL2\_STRING and
          MORTGAGE\_COL30\_STRING~\cite{fannie-mae}, plus
          ENWIK9~\cite{enwik9}.
\end{itemize}

\textbf{Held-out datasets:} Out of these, we selected 8 as "held-out" datasets, which are never used in any evaluation during evolution. Only the remaining 34 datasets were used for code evolution. We retained all synthetic and integer datasets and 2 string datasets for evolution, as they give insight into different data types. \emph{The details of full dataset list and heldout dataset are included in appendix.}

\textbf{Progressive Dataset Strategy:} All search methods started from same initial code, and ran for fixed 150 iterations, while our method ran for T=9 iterations. The evolution of code across all methods was divided into two phases:
\begin{itemize}
    \item For the first 100 iterations of search methods and $M=1\rightarrow6$ of our method, only 10 datasets (4 synthetic, 2 FCBench, 2 integer, 2 string) are used, each capped at 10\,MB. This is to speed up evaluation of early iterations.
    \item For the next 50 iterations of search methods and $M=7\rightarrow9$ of our method, all 34 datasets (including the previous 10) are used at full size, so that the code evolves over full-sized data.
\end{itemize} 

After each method generated its best code, final benchmarking was done over the complete set of 42 datasets (including 8 held-out datasets) and is reported in this paper.

\subsection{Metrics and Evaluation}
\label{sec:exp-eval-metric}

In our method, a single run does a ``warm up pass'' (to avoid outliers) and then reports average of throughputs and ratios over 10 iterations. We repeated each run $\rho$ times, and computed median of throughputs per dataset, to suppress hardware noise. Inter-Quartile Range (IQR) was also reported to visualize spread of the noise. $\rho=3$ during evolution and $\rho=10$ during final benchmarking. These median compression and decompression throughputs were then used to compute the speedup $S(k)$ as defined in Eq.~\ref{eq:objective}, the aggregate score of a candidate kernel $k$ shared by all search methods.

To benchmark our evaluations, we relied on the open source Velox execution engine for data processing systems~\cite{velox-vldb}. Specifically, we used the cuDF library~\cite{velox-cudf-blog} integration with Velox, which enables GPU acceleration of queries~\cite{velox-cudf-nvidia} using \texttt{ucx-exchange}~\cite{velox-ucx-exchange} for inter-GPU data transfer. This relies on \texttt{nvcomp} and indirectly LZ4, thereby benefiting from any optimizations discovered by our method.

\paragraph{Environment:}
All evaluation and benchmarking was done on single NVIDIA H100 GPU with 80\,GB HBM3, 16 CPU cores and 256\,GB RAM, running RHEL 9, with CUDA 12.8 and nvCOMP 5.0.0 as baseline. All search methods used the same LLM: \emph{Claude-Opus-4.8}~\cite{claude-opus-4-8}, our method used Claude Code 2.1.220.

\subsection{Results}
\label{sec:exp-results}

\begin{table}[t]
  \centering
  \footnotesize
  \setlength{\tabcolsep}{6pt}
  \begin{tabular}{@{}llcccc@{}}
  \toprule
  Method & Prompt & c$\times$ & d$\times$ & $S$ & ratio$\times$ \\
  \midrule
  OpenEvolve        & P1            & 0.50 & 0.07 & 0.19 & 1.02 \\
                    & P2            & 0.48 & 0.08 & 0.20 & 1.04 \\
  % \addlinespace
  \midrule
  AdaEvolve         & P1            & 0.26 & 1.08 & 0.53 & 1.04 \\
                    & P2$^\dagger$  & ---    & ---    & 0    & ---    \\
  % \addlinespace
  \midrule
  SimpleTES         & P1            & 0.45 & 0.07 & 0.18 & 1.04 \\
                    & P2$^\dagger$  & ---    & ---    & 0    & ---    \\
  % \addlinespace
  \midrule
  EvoX              & P1$^\dagger$  & ---    & ---    & 0    & ---    \\
                    & P2            & 0.35 & 1.53 & 0.73 & 1.01 \\
  \midrule
  MARCO: Kernel 1   & P3           & \textbf{2.03} & \textbf{2.06} & \textbf{2.04} & 1.00 \\
  MARCO: Kernel 2   & P3           & \textbf{1.99} & \textbf{5.36} & \textbf{3.27} & 0.86 \\
  \bottomrule
  \end{tabular}
  \caption{Final benchmark over all 42 datasets: c$\times$, d$\times$, and objective are defined in $S$ (Eq.~\ref{eq:objective}), ratio$\times$~$\ge 1$ matches or beats nvCOMP's compression). Both of our kernels beat nvCOMP and every search baseline.
  $^\dagger$Fails the correctness round-trip at full size---no valid kernel (reported as $0$).}
  \label{tab:results}
\end{table}

Table~\ref{tab:results} shows that our method easily outperforms evolutionary search based on a sole LLM as mutator. Our Pareto pair leads: Kernel~1 gives $S=2.04$ while matching  nvCOMP's ratio, and Kernel~2 gives $S=3.27$ by trading ratio. OpenEvolve, AdaEvolve, EvoX and SimpleTES all fail to match nvCOMP's throughput overall, all $S<1$. Only AdaEvolve (P1: $1.08$) and EvoX's (P2:$1.50$) decompression beats it but still behind Kernel 1 and 2. Full dataset benchmark table and more detailed evaluation is included in appendix.

AdaEvolve, EvoX, and SimpleTES, at least once, failed the round-trip correctness on MIRANDA3D (FCBench dataset)—a 32-bit size field, generated by AdaEvolve, overflows at its 4 GB size. Their kernel worked for the first 100 iterations, where data is capped at 10\,MB, but over the next 50 iterations at full size 34 datasets, where the 4\,GB MIRANDA3D enters the suite, they never fixed the bug, so had no valid candidate to report. This exposes the \textbf{weakness of the single-LLM-as-mutator} pipeline: with \textbf{no dedicated Reviewer Agent} to diagnose the cause, the failure persists across all 50 iterations.

\begin{table}[t]
\centering\footnotesize
\setlength{\tabcolsep}{5pt}
\begin{tabular}{@{}lccccc@{}}
\toprule
 & \textbf{MARCO} & EvoX & Ada & SimpleTES & Open \\
 & \textbf{(ours)} & & Evolve & & Evolve \\
\midrule
Input  & \textbf{0.76\,M} & 30.5\,M & 33.4\,M & 5.3\,M & 34.5\,M \\
Output & \textbf{2.0\,M}  & 0.56\,M & 0.80\,M & 1.6\,M & 0.61\,M \\
\bottomrule
\end{tabular}
\caption{LLM usage per method}
\label{tab:tokens}
\end{table}

\paragraph{LLM Usage cost:}
Table~\ref{tab:tokens} contrasts token usage across methods. Three of the search baselines: EvoX, AdaEvolve, and OpenEvolve, are \emph{input}-dominated; each sends 30--35\,M input tokens against under 1\,M output; because every mutation step re-feeds multiple large prior programs as inspiration into the prompt. SimpleTES is lighter on input (5.3\,M) and heavier on output (1.6\,M), as it re-feeds less context but emits more per step. MARCO inverts the pattern entirely---0.76\,M input against 2.0\,M output---since its agents generate and reason rather than re-feed context, and output tokens are more expensive than input tokens. (Building seven combinations of three ideas requires generation of seven instances of the following: code base, evaluation, review, research, and report.) Despite the heavier output, MARCO is the only method whose kernels beat nvCOMP (Table~\ref{tab:results}), so the spend buys the only usable result.

\subsection{Ablation Study}
\label{sec:exp-ablation}

\paragraph{Without Research Agent}
To verify the impact of using a Research Agent, we re-ran the experiment without it: the Coding Agent mutates code directly with no web or literature tools (else it would take on the research role itself), and the Reviewer Agent is barred from suggesting ideas for the next iteration.

Its best kernel---a fixed 8\,KB independent-chunk LZ4 kernel, one thread per chunk to compress and one warp per chunk to decompress---reaches $S=1.5$ but concedes ratio ($0.96\times$) as shown in Table~\ref{tab:ablation1}. Both of our Research-Agent kernels (Sec.~\ref{sec:cs-algos}) beat it: Kernel~1 nearly doubles throughput at parity ratio, and Kernel~2 more than doubles it again by trading ratio.

\begin{center}
\footnotesize
\setlength{\tabcolsep}{5pt}
\begin{tabular}{@{}lcccc@{}}
\toprule
 & comp$\times$ & decomp$\times$ & $S(k)$ & ratio$\times$ \\
\midrule
No Research Agent      & 1.28 & 1.74 & 1.50 & 0.96 \\
Kernel~1 (ratio-safe)  & \textbf{2.03} & \textbf{2.06} & \textbf{2.04} & \textbf{1.00} \\
Kernel~2 (throughput)  & \textbf{1.99} & \textbf{5.36} & \textbf{3.27} & 0.86 \\
\bottomrule
\end{tabular}
\captionof{table}{Ablation Study: Without Research Agent}
\label{tab:ablation1}
\end{center}

The gains it forgoes---warp-cooperative long matches, larger effective windows, ratio-preserving token layouts---are exactly the ideas the Research Agent surfaced from the literature and direct mutation never reached.

\paragraph{Without Reviewer Agent}
The AdaEvolve(P2), SimpleTES(P2) and EvoX(P1) baselines (Sec.~\ref{sec:exp-results}) offer indirect evidence for the Reviewer Agent's role: a pipeline with no dedicated diagnostic stage ran 50 full-size iterations without ever locating the 32-bit overflow that zeroed its score on s. Our Reviewer Agent fills exactly this role---contrasting predicted against measured results to surface the root cause of a 
regression---so that a correctness bug is diagnosed and repaired rather than silently carried forward.

\paragraph{Combinatorial idea exploration:} the design principle of Sec~\ref{sec:method-principles}. At each version the Coding Agent builds all seven combinations of the round's top three ideas and the Evaluator promotes the best, against two cheaper policies that skip the sweep: greedy best-single and apply-all (A+B+C).
\begin{center}
\footnotesize
\setlength{\tabcolsep}{6pt}
\begin{tabular}{@{}lccc@{}}
\toprule
 & solo (best single) & A+B+C & full sweep \\
\midrule
evals / version & 3     & 1    & 7 \\
optimal steps   & 12/20 & 1/20 & \textbf{20/20} \\
\bottomrule
\end{tabular}
\captionof{table}{Ablation Study: Combinatorial idea exploration}
\label{tab:ablation2}
\end{center}
Being a superset of both, the sweep is never worse, and alone reaches super-additive optima greedy provably cannot---at P1 v2, A+C gives $S=3.48$ while the best singleton A alone gives only $2.02$ and C alone $1.85$. As shown in Table~\ref{tab:ablation2}, a combination is the promoted champion in \textbf{8 of 20} steps. It includes two of the three final kernels. Apply-all is the wrong default: optimal in only 1 of 20 and sometimes catastrophic, collapsing to $S=0.56$ when one idea poisons the stack.

% \textcolor{red}{\subsection{Limitations}}
% \label{sec:exp-limitations}

% \begin{itemize}
%     \item \textbf{Evaluation cost.} Building all seven combinations of the round's top three ideas costs seven code generations and evaluations per version, along with per iteration review and research and a final report generation. That's why our method had generated the most output tokens, usually expensive than input tokens, but our input tokens are way less. We report per-method token usage (Table~\ref{tab:tokens}) so cost-effectiveness can be weighed directly.
%     \item \textbf{Generality untested.} Demonstrated on one problem (GPU LZ4) and one GPU (H100); while repeatedly tested and is guaranteed to work on our problem but whether the pipeline, particularly the Research Agent's advantage, transfers to other discovery tasks is not shown.
%     \item \textbf{Single LLM by design.} We fix the model to Claude-Opus-4.8 across every method on purpose: the study compares search pipelines, not LLMs. We assume a stronger model would only push our results higher, and that a weaker model paired with our method would still beat plain evolutionary search; confirming this across model tiers is left to future work.
% \end{itemize}

%% file: conclusion.tex
\section{Conclusion and Future Work}
\label{sec:conclusion}

Automated algorithm discovery and optimization is a cutting edge endeavor, and several templates have been proposed over the past few years, most notably LLM-backed evolutionary coding agents. Our research and experimentation has revealed that these have limitations, as demonstrated by the fact that they were outperformed by our LLM-backed multi-agent workflow (MARCO), using prompts and external knowledge (accessed via tools and MCP servers), with no manual configuration or coding. The key to this performance improvement lay in the separation of duties in the optimization process, where role-based agents used a common LLM in different ways to produce novel, diverse, and efficient algorithms (with code). Our method improved the classic LZ4 data compression/decompression performance, even compared to the highly optimized closed-source \texttt{nvCOMP} library, thereby providing proof of MARCO's efficiency with a well-chosen use case.

In future work, we will select other use cases to refine and enhance MARCO. Similarly, we will extend our experimentation to include other frontier models and their associated assistants for coding and research (e.g., OpenAI models with Codex, Gemini models with Gemini-CLI). Building on our evaluations in this paper, we will further investigate the limitations of evolutionary coding agents, and attempt to understand why and in what situations they perform poorly.

%% file: appendix_section.tex
% =====================================================================
%  appendix.tex =====================================================================
\frenchspacing  % DO NOT CHANGE THIS
\section{Appendix A: Datasets}
\label{sec:appendix-datsets}

Table~\ref{tab:datasets} lists the complete 42 benchmark datasets along with their source, size, entropy and data type. As synthetic datasets are generated by us their entropy wasn't computed. Details of synthetic datasets:
\begin{itemize}
    \item \textbf{Zeros}: All bytes were 0.
    \item \textbf{Repetitive}: A fixed 16 byte string was repeated multiple times.
    \item \textbf{Random}: All bytes were pseudo-random values generated with default seed of 1.
    \item \textbf{Mixed}: This dataset was equally divided into three parts. First part values were all Zeros data, second part values were all Repetitive data, and third part values were all Random data.
\end{itemize}
All the other datasets source are defined in table and their references are cited in Section 5.1.
Some datasets names are shortened to fit in table:
\begin{itemize}
    \item Mortgage-c0: MORTGAGE\_COL0\_LONG
    \item USCensus-c8: USCENSUS\_COL8\_INT32
    \item Mortgage-c2: MORTGAGE\_COL2\_STRING
    \item Mortgage-c30: MORTGAGE\_COL30\_STRING
\end{itemize}

% ===== Dataset details (auto-generated) =====

\begin{table}[!t]
\centering
\scriptsize
\setlength{\tabcolsep}{4pt}
\begin{minipage}[t]{0.48\textwidth}
\centering
\begin{tabular}{llrrc}
\toprule
Dataset & Source & Size & Entropy & Type \\
\midrule
\multicolumn{5}{@{}l}{\textbf{Synthetic}} \\
\quad Random & Synthetic & 1\,GB & --- & S \\
\quad Zeros & Synthetic & 1\,GB & --- & S \\
\quad Repetitive & Synthetic & 1\,GB & --- & S \\
\quad Mixed & Synthetic & 1\,GB & --- & S \\
\addlinespace[2pt]
\multicolumn{5}{@{}l}{\textbf{Integer}} \\
\quad Mortgage-c0 & Fannie Mae & 170\,MB & 18.41 & L \\
\quad USCensus-c8 & Public BI & 12\,MB & 2.08 & I \\
\addlinespace[2pt]
\multicolumn{5}{@{}l}{\textbf{String}} \\
\quad Mortgage-c2 & Fannie Mae & 3.5\,GB & 0.23 & Str \\
\quad Mortgage-c30 & Fannie Mae & 340\,MB & 0.37 & Str \\
\quad enwik9 & Wikipedia & 954\,MB & 5.16 & Str \\
\addlinespace[2pt]
\multicolumn{5}{@{}l}{\textbf{FCBench: HPC}} \\
\quad msg\_bt & FCBench & 254\,MB & 23.67 & D \\
\quad num\_brain & FCBench & 135\,MB & 23.97 & D \\
\quad num\_control & FCBench & 152\,MB & 24.14 & D \\
\quad rsim & FCBench & 90\,MB & 18.50 & F \\
\quad astro\_mhd & FCBench & 523\,MB & 0.97 & D \\
\quad astro\_pt & FCBench & 640\,MB & 26.32 & D \\
\quad miranda3d & FCBench & 4.0\,GB & 23.08 & F \\
\quad turbulence & FCBench & 64\,MB & 23.73 & F \\
\quad wave & FCBench & 512\,MB & 25.27 & F \\
\quad h3d\_temp & FCBench & 95\,MB & 23.54 & F \\
\multicolumn{5}{@{}l}{\textbf{FCBench: Time Series}} \\
\quad citytemp & FCBench & 11\,MB & 9.43 & F \\
\quad ts\_gas & FCBench & 293\,MB & 13.95 & F \\
\quad phone\_gyro & FCBench & 319\,MB & 14.77 & D \\
\quad wesad\_chest & FCBench & 260\,MB & 13.86 & D \\
\quad jane\_street & FCBench & 1.7\,GB & 26.07 & D \\
\quad nyc\_taxi & FCBench & 681\,MB & 13.17 & D \\
\quad spain\_gas & FCBench & 846\,MB & 8.66 & D \\
\quad solar\_wind & FCBench & 404\,MB & 14.06 & F \\
\addlinespace[2pt]
\multicolumn{5}{@{}l}{\textbf{FCBench: Observational}} \\
\quad acs\_wht & FCBench & 215\,MB & 20.13 & F \\
\quad hdr\_night & FCBench & 512\,MB & 9.03 & F \\
\quad hdr\_palermo & FCBench & 804\,MB & 9.34 & F \\
\quad hst\_uvis & FCBench & 104\,MB & 15.61 & F \\
\quad hst\_ir & FCBench & 23\,MB & 15.04 & F \\
\quad spitzer & FCBench & 157\,MB & 20.54 & F \\
\quad g24\_78 & FCBench & 1.2\,GB & 26.02 & F \\
\quad jw\_mirimage & FCBench & 161\,MB & 23.16 & F \\
\addlinespace[2pt]
\multicolumn{5}{@{}l}{\textbf{FCBench: Database}} \\
\quad tpch\_order & FCBench & 114\,MB & 23.40 & D \\
\quad tpcxbb\_store & FCBench & 753\,MB & 16.74 & D \\
\quad tpcxbb\_web & FCBench & 941\,MB & 17.64 & D \\
\quad tpch\_line & FCBench & 915\,MB & 8.87 & F \\
\quad tpcds\_cat & FCBench & 165\,MB & 17.34 & F \\
\quad tpcds\_store & FCBench & 264\,MB & 15.17 & F \\
\quad tpcds\_web & FCBench & 82\,MB & 17.33 & F \\
\bottomrule
\end{tabular}
\end{minipage}
\caption{Benchmark datasets used throughout the paper, grouped by category. Type: S=Synthetic byte stream, L=Long (64-bit), I=Integer (32-bit), F=32-bit float, D=64-bit float, Str=String. Entropy is in bits/value for numeric columns and bits/byte for byte streams (FCBench values from the FCBench suite).}
\label{tab:datasets}
\end{table}

\section{Appendix B: Results}
\label{sec:appendix-results}

\subsection{Run-to-run Variability}
\label{sec:appendix-iqr}

\begin{figure*}[!t]
\centering
\includegraphics[width=0.85\textwidth]{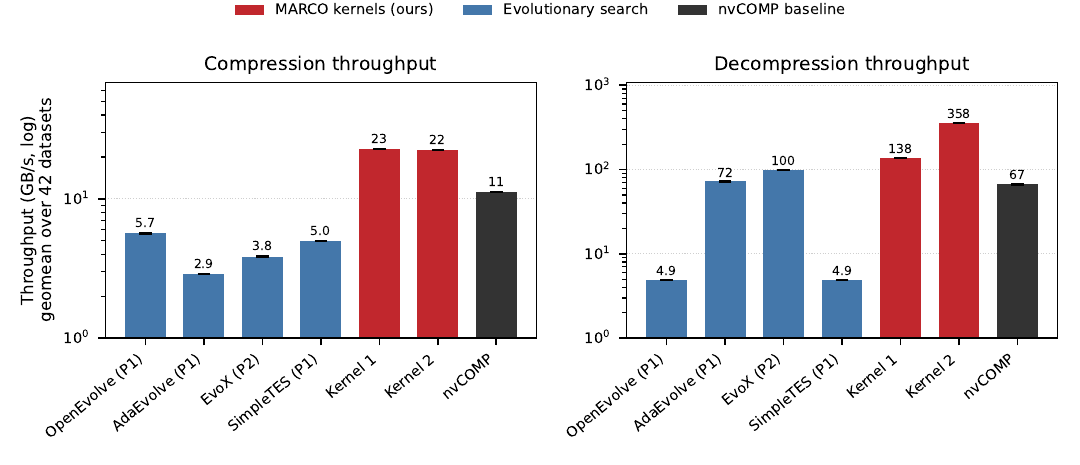}
\caption{Aggregated compression and decompression throughput (geometric mean
over 42 datasets, log scale). Bar height is the aggregated median; black
whiskers show the aggregated IQR ($\pm$IQR$/2$ about the median). The whiskers
are barely visible because the IQR is under $1\%$ of the median for nearly every
method --- the measurements are highly reproducible.}
\label{fig:iqr}
\end{figure*}

To characterise measurement stability we aggregate, for each method, both the
per-dataset median throughput and its interquartile range (IQR) across all 42
datasets. Because throughput spans several orders of magnitude across datasets,
we aggregate with the geometric mean --- the same aggregator used for the
speedup in Section 5. Values are taken from prompt P1, except EvoX which is
taken from P2; nvCOMP is the P1 baseline. Table~\ref{tab:agg-iqr} reports the
aggregated median and IQR, and Figure~\ref{fig:iqr} shows the median (bar) with
the IQR as a spread. Across every method the aggregated IQR is below $1\%$ of
the median (at most $2.2\%$, for nvCOMP decompression), i.e.\ the benchmark is
highly reproducible and the ranking is not an artifact of run-to-run noise.

\begin{table*}[!t]
\centering
\footnotesize
\setlength{\tabcolsep}{10pt}
\begin{tabular}{lrrrr}
\toprule
& \multicolumn{2}{c}{\textbf{Compression}} & \multicolumn{2}{c}{\textbf{Decompression}} \\
\cmidrule(lr){2-3}\cmidrule(lr){4-5}
Method & Median & IQR & Median & IQR \\
\midrule
OpenEvolve & 5.65 & 0.01 & 4.91 & 0.01 \\
AdaEvolve & 2.91 & 0.00 & 72.1 & 0.20 \\
EvoX & 3.85 & 0.02 & 99.5 & 0.69 \\
SimpleTES & 5.00 & 0.01 & 4.94 & 0.01 \\
Kernel 1 & 22.8 & 0.05 & 137.5 & 0.24 \\
Kernel 2 & 22.4 & 0.05 & 358.4 & 1.22 \\
nvCOMP & 11.2 & 0.06 & 66.8 & 1.44 \\
\bottomrule
\end{tabular}
\caption{Aggregated throughput (GB/s) across the 42 datasets: geometric mean of
the per-dataset median, and geometric mean of the per-dataset IQR (run-to-run
spread). Sourced from P1, except EvoX (P2); nvCOMP is the P1 baseline.}
\label{tab:agg-iqr}
\end{table*}

\subsection{Per-Dataset Throughput and Compression Ratio}

We tabulate our complete dataset benchmark here in three tables. All these tables have all 42 datasets in rows and P1 and P2 as columns corresponding to prompt P1 and prompt P2 as mentioned in Section 5. These columns have sub-columns, one for each method: OpenEvolve (Open), AdaEvolve (Ada), EvoX, SimpleTES(STES), MARCO Kernel 1 (K1), and MARCO Kernel 2(K2).
\begin{itemize}
    \item Table~\ref{tab:cmp-compress} shows compression throughputs (GB/s), 
    \item Table~\ref{tab:cmp-decompress} shows decompression throughputs (GB/s), and
    \item Table~\ref{tab:cmp-ratio} shows compression ratio/factor.
\end{itemize}

It is evident from the table that MARCO's K1 and K2 beats evolutionary search methods almost in all cases in terms of throughput speeds, which was the primary objective of our use-case.

% ===== compression throughput (GB/s) (P1 vs P2, auto-generated) =====

\begin{table*}[!t]
\centering
\footnotesize
\setlength{\tabcolsep}{4pt}
\resizebox{\ifdim\width>\textwidth\textwidth\else\width\fi}{!}{%
\begin{tabular}{l|rrrrrrr|rrrrrrr}
\toprule
& \multicolumn{7}{c}{\textbf{P1}} & \multicolumn{7}{c}{\textbf{P2}} \\
\cmidrule(lr){2-8}\cmidrule(lr){9-15}
Dataset & Open & Ada & EvoX & STES & K1 & K2 & nvCOMP & Open & Ada & EvoX & STES & K1 & K2 & nvCOMP \\
\midrule
Random & 23.1$^{*}$ & 7.2 & 23.1$^{*}$ & \textbf{32.7} & 30.0$^{*}$ & 31.4$^{*}$ & 8.2 & 32.0$^{*}$ & 29.0$^{*}$ & 14.1$^{*}$ & 23.0$^{*}$ & 30.0$^{*}$ & 31.4$^{*}$ & 8.2 \\
Zeros & \textbf{102.2} & 6.7 & 96.3$^{*}$ & 74.7 & 71.0 & 41.3 & 82.1 & 73.6 & 73.8 & 75.2 & 13.0 & 71.0 & 41.3 & 82.1 \\
Repetitive & \textbf{102.7} & 6.7 & 95.4$^{*}$ & 74.0 & 74.7 & 42.3 & 82.1 & 72.8 & 74.8 & 76.1 & 13.0 & 74.7 & 42.3 & 82.1 \\
Mixed & 30.4$^{*}$ & 4.4 & 28.8$^{*}$ & 28.6$^{*}$ & \textbf{42.2} & 33.0$^{*}$ & 16.7 & 28.3$^{*}$ & 29.0$^{*}$ & 9.5 & 12.3 & \textbf{42.2} & 33.0$^{*}$ & 16.7 \\
\midrule
Mortgage-c0 & 18.9 & 5.6 & 19.7 & 17.3 & \textbf{53.3} & 30.5 & 49.7 & 17.5 & 43.9 & 15.7 & 11.0 & \textbf{53.3} & 30.5 & 49.7 \\
USCensus-c8 & 0.3 & 1.7$^{*}$ & 0.3 & 0.3 & \textbf{5.5} & 1.1$^{*}$ & 0.9 & 0.3 & 2.7$^{*}$ & 0.3 & 2.5$^{*}$ & \textbf{5.5} & 1.1$^{*}$ & 0.9 \\
\midrule
Mortgage-c2 & 77.9 & 6.6 & 75.7 & 67.5 & 79.4 & 44.1 & 79.4 & 65.1 & \textbf{84.2} & 66.5 & 12.6 & 79.4 & 44.1 & 79.4 \\
Mortgage-c30 & 24.0 & 6.3 & 24.8 & 20.5 & \textbf{61.2} & 35.1 & 38.8 & 21.7 & 54.4$^{*}$ & 22.1 & 12.5 & \textbf{61.2} & 35.1 & 38.8 \\
enwik9 & 8.2 & 1.6 & 7.2 & 7.2 & 18.6$^{*}$ & \textbf{21.3} & 11.5 & 7.5 & 11.1 & 1.6 & 6.6 & 18.6$^{*}$ & \textbf{21.3} & 11.5 \\
\midrule
msg\_bt & 4.1 & 2.3 & 2.3 & 1.8 & 24.9$^{*}$ & \textbf{26.9} & 9.1 & 1.9 & 6.2 & 2.9 & 7.1 & 24.9$^{*}$ & \textbf{26.9} & 9.1 \\
num\_brain & 4.7 & 6.5 & 5.6 & 5.2 & \textbf{22.3} & 21.2$^{*}$ & 10.5 & 5.8 & 19.2$^{*}$ & 5.8 & 18.3$^{*}$ & \textbf{22.3} & 21.2$^{*}$ & 10.5 \\
num\_control & 2.4 & 6.2 & 2.2 & 1.8 & \textbf{21.9} & 19.5$^{*}$ & 9.0 & 2.0 & 11.5$^{*}$ & 2.8 & 13.1$^{*}$ & \textbf{21.9} & 19.5$^{*}$ & 9.0 \\
rsim & 1.3 & 3.8 & 1.3 & 0.9 & \textbf{25.8} & 17.5$^{*}$ & 7.9 & 1.1 & 6.8 & 1.4 & 10.3$^{*}$ & \textbf{25.8} & 17.5$^{*}$ & 7.9 \\
astro\_mhd & 16.2 & 5.9 & 15.6 & 11.8 & \textbf{56.7} & 36.8 & 43.1 & 13.2 & 40.9 & 15.2 & 11.9 & \textbf{56.7} & 36.8 & 43.1 \\
astro\_pt & 17.5$^{*}$ & 7.0 & 16.2$^{*}$ & 17.5$^{*}$ & 28.2$^{*}$ & \textbf{30.0} & 8.3 & 19.5$^{*}$ & 27.6$^{*}$ & 10.1$^{*}$ & 21.8$^{*}$ & 28.2$^{*}$ & \textbf{30.0} & 8.3 \\
miranda3d & 21.1$^{*}$ & 5.2 & --- & 21.6$^{*}$ & 33.3$^{*}$ & \textbf{34.6} & 8.3 & 22.4$^{*}$ & --- & 8.7$^{*}$ & --- & 33.3$^{*}$ & \textbf{34.6} & 8.3 \\
turbulence & 2.4 & 5.9 & 3.2 & 3.2 & \textbf{20.8} & 17.8$^{*}$ & 8.6 & 3.4 & 13.7$^{*}$ & 4.9 & 14.1$^{*}$ & \textbf{20.8} & 17.8$^{*}$ & 8.6 \\
wave & 3.6 & 2.6 & 3.1 & 2.1 & 24.3$^{*}$ & \textbf{29.4} & 9.2 & 2.3 & 12.2$^{*}$ & 2.7 & 10.2$^{*}$ & 24.3$^{*}$ & \textbf{29.4} & 9.2 \\
h3d\_temp & 2.2 & 4.7 & 2.3 & 1.8 & \textbf{20.9} & 17.0$^{*}$ & 10.9 & 2.2 & 8.3 & 2.0 & 11.4$^{*}$ & \textbf{20.9} & 17.0$^{*}$ & 10.9 \\
citytemp & 0.1 & 0.9$^{*}$ & 0.1 & 0.1 & \textbf{3.0} & 2.7$^{*}$ & 0.8 & 0.1 & 1.1$^{*}$ & 0.1 & 1.6$^{*}$ & \textbf{3.0} & 2.7$^{*}$ & 0.8 \\
ts\_gas & 2.2 & 1.6 & 1.8 & 1.7 & 18.1$^{*}$ & \textbf{18.5} & 10.3 & 1.7 & 8.3 & 2.2 & 6.4 & 18.1$^{*}$ & \textbf{18.5} & 10.3 \\
phone\_gyro & 2.6 & 1.5 & 2.1 & 1.9 & \textbf{17.0} & 16.1$^{*}$ & 9.4 & 2.0 & 7.6 & 1.9 & 5.4 & \textbf{17.0} & 16.1$^{*}$ & 9.4 \\
wesad\_chest & 3.6 & 1.7 & 3.8 & 3.7 & 16.7$^{*}$ & \textbf{24.3} & 13.8 & 3.8 & 12.3 & 2.1 & 6.7 & 16.7$^{*}$ & \textbf{24.3} & 13.8 \\
jane\_street & 13.8$^{*}$ & 2.2 & 12.0$^{*}$ & 10.9$^{*}$ & 25.1$^{*}$ & \textbf{33.0} & 8.4 & 11.3$^{*}$ & 9.8$^{*}$ & 3.4 & 6.8 & 25.1$^{*}$ & \textbf{33.0} & 8.4 \\
nyc\_taxi & 7.7 & 1.4 & 7.6 & 8.0 & 15.7$^{*}$ & \textbf{25.3} & 12.9 & 8.1 & 11.1 & 1.9 & 6.7 & 15.7$^{*}$ & \textbf{25.3} & 12.9 \\
spain\_gas & 10.2 & 2.7 & 10.2 & 9.9 & \textbf{25.3} & 16.1 & 16.4 & 10.4 & 21.7$^{*}$ & 4.1 & 9.2 & \textbf{25.3} & 16.1 & 16.4 \\
solar\_wind & 3.0 & 1.1 & 2.4 & 2.3 & 14.7$^{*}$ & \textbf{28.7} & 8.2 & 2.4 & 5.0 & 1.8 & 3.9 & 14.7$^{*}$ & \textbf{28.7} & 8.2 \\
acs\_wht & 7.8 & 5.3 & 8.7 & 7.6 & \textbf{38.0} & 33.1$^{*}$ & 10.9 & 9.2 & 26.3$^{*}$ & 6.0 & 14.2$^{*}$ & \textbf{38.0} & 33.1$^{*}$ & 10.9 \\
hdr\_night & 4.7 & 1.5 & 4.9 & 4.5 & 16.1$^{*}$ & \textbf{25.3} & 10.1 & 4.8 & 12.9$^{*}$ & 2.4 & 7.3 & 16.1$^{*}$ & \textbf{25.3} & 10.1 \\
hdr\_palermo & 5.8 & 1.6 & 5.6 & 5.0 & 17.3$^{*}$ & \textbf{27.1} & 10.5 & 5.8 & 14.4$^{*}$ & 2.5 & 8.0 & 17.3$^{*}$ & \textbf{27.1} & 10.5 \\
hst\_uvis & 4.2 & 5.0 & 4.6 & 4.0 & \textbf{35.2} & 22.9$^{*}$ & 8.4 & 4.8 & 16.0$^{*}$ & 4.6 & 10.7$^{*}$ & \textbf{35.2} & 22.9$^{*}$ & 8.4 \\
hst\_ir & 0.7 & 3.6$^{*}$ & 0.7 & 0.6 & \textbf{12.2} & 6.9$^{*}$ & 3.0 & 0.7 & 4.0$^{*}$ & 0.9 & 5.4$^{*}$ & \textbf{12.2} & 6.9$^{*}$ & 3.0 \\
spitzer & 5.7 & 5.2 & 6.3 & 6.2 & \textbf{35.3} & 28.7$^{*}$ & 12.4 & 7.4 & 23.0$^{*}$ & 5.5 & 12.7$^{*}$ & \textbf{35.3} & 28.7$^{*}$ & 12.4 \\
g24\_78 & 18.5$^{*}$ & 7.2 & 20.0$^{*}$ & 26.4$^{*}$ & 30.4$^{*}$ & \textbf{32.2} & 8.2 & 26.8$^{*}$ & 29.6$^{*}$ & 16.3$^{*}$ & 23.2$^{*}$ & 30.4$^{*}$ & \textbf{32.2} & 8.2 \\
jw\_mirimage & 4.4 & 5.7 & 4.8 & 4.2 & \textbf{24.3} & 22.1$^{*}$ & 10.2 & 5.0 & 15.1$^{*}$ & 4.5 & 16.6$^{*}$ & \textbf{24.3} & 22.1$^{*}$ & 10.2 \\
tpch\_order & 1.6 & 1.1 & 1.8 & 1.8 & 12.1$^{*}$ & \textbf{21.2} & 6.2 & 1.8 & 4.2 & 1.8 & 4.1 & 12.1$^{*}$ & \textbf{21.2} & 6.2 \\
tpcxbb\_store & 8.1 & 1.2 & 8.5 & 9.1 & 14.7$^{*}$ & \textbf{29.2} & 13.2 & 9.1 & 9.9 & 1.8 & 6.0 & 14.7$^{*}$ & \textbf{29.2} & 13.2 \\
tpcxbb\_web & 9.6 & 1.2 & 10.0 & 10.8 & 14.7$^{*}$ & \textbf{30.0} & 12.5 & 10.7 & 9.5 & 1.8 & 5.9 & 14.7$^{*}$ & \textbf{30.0} & 12.5 \\
tpch\_line & 12.1$^{*}$ & 1.4 & 10.8 & 12.0$^{*}$ & 15.9$^{*}$ & \textbf{29.4} & 11.3 & 11.9$^{*}$ & 9.2 & 2.0 & 6.0 & 15.9$^{*}$ & \textbf{29.4} & 11.3 \\
tpcds\_cat & 1.4 & 1.2 & 1.0 & 0.8 & 14.3$^{*}$ & \textbf{24.4} & 10.4 & 0.9 & 3.6 & 2.0 & 3.1 & 14.3$^{*}$ & \textbf{24.4} & 10.4 \\
tpcds\_store & 2.8 & 1.2 & 2.0 & 1.9 & 16.7$^{*}$ & \textbf{25.6} & 11.1 & 2.0 & 5.9 & 2.1 & 3.6 & 16.7$^{*}$ & \textbf{25.6} & 11.1 \\
tpcds\_web & 0.8 & 1.1 & 0.6 & 0.5 & 13.8$^{*}$ & \textbf{19.4} & 7.9 & 0.5 & 2.1 & 1.5 & 3.1 & 13.8$^{*}$ & \textbf{19.4} & 7.9 \\
\bottomrule
\end{tabular}%
}
\caption{Per-dataset compression throughput (GB/s) for GPU LZ4 on an NVIDIA H100 (median of 10 runs) across all 42 datasets, under both prompt formulations: P1 and P2. Methods: Open=OpenEvolve, Ada=AdaEvolve, EvoX, STES=SimpleTES, and our two \textsc{Marco} kernels K1/K2 (identical across prompts). \textbf{Bold} marks the best value for each dataset across both prompts. `---' marks a round-trip failure (32-bit size-field overflow at the single $\geq$4\,GiB dataset, miranda3d), matching the failure detailed in Section 5.3. A superscript $^{*}$ marks method values that beat the nvCOMP baseline; nvCOMP is the measurement with P1 run, shown identically under both prompts.}
\label{tab:cmp-compress}
\end{table*}

% ===== decompression throughput (GB/s) (P1 vs P2, auto-generated) =====

\begin{table*}[!t]
\centering
\footnotesize
\setlength{\tabcolsep}{4pt}
\resizebox{\ifdim\width>\textwidth\textwidth\else\width\fi}{!}{%
\begin{tabular}{l|rrrrrrr|rrrrrrr}
\toprule
& \multicolumn{7}{c}{\textbf{P1}} & \multicolumn{7}{c}{\textbf{P2}} \\
\cmidrule(lr){2-8}\cmidrule(lr){9-15}
Dataset & Open & Ada & EvoX & STES & K1 & K2 & nvCOMP & Open & Ada & EvoX & STES & K1 & K2 & nvCOMP \\
\midrule
Random & 50.8 & \textbf{444.6} & 51.3 & 49.3 & 389.9$^{*}$ & 420.3$^{*}$ & 203.7 & 44.6 & 407.9$^{*}$ & 347.6$^{*}$ & 77.3 & 389.9$^{*}$ & 420.3$^{*}$ & 203.7 \\
Zeros & 52.8 & 52.6 & 53.2 & 50.2 & 675.9$^{*}$ & \textbf{911.3} & 280.3 & 50.2 & 381.9$^{*}$ & 395.5$^{*}$ & 51.9 & 675.9$^{*}$ & \textbf{911.3} & 280.3 \\
Repetitive & 53.2 & 52.5 & 53.5 & 50.2 & 675.6$^{*}$ & \textbf{911.5} & 280.7 & 50.4 & 408.8$^{*}$ & 406.0$^{*}$ & 51.6 & 675.6$^{*}$ & \textbf{911.5} & 280.7 \\
Mixed & 40.9 & 303.5$^{*}$ & 51.5 & 36.4 & \textbf{681.6} & 650.4$^{*}$ & 232.4 & 45.0 & 463.7$^{*}$ & 431.5$^{*}$ & 66.3 & \textbf{681.6} & 650.4$^{*}$ & 232.4 \\
\midrule
Mortgage-c0 & 4.0 & 47.3 & 4.1 & 5.6 & 351.2$^{*}$ & \textbf{397.7} & 113.6 & 4.2 & 202.1$^{*}$ & 226.8$^{*}$ & 44.8 & 351.2$^{*}$ & \textbf{397.7} & 113.6 \\
USCensus-c8 & 0.1 & 2.6 & 0.1 & 0.1 & 5.5$^{*}$ & \textbf{15.1} & 2.7 & 0.1 & 1.7 & 3.0$^{*}$ & 3.0$^{*}$ & 5.5$^{*}$ & \textbf{15.1} & 2.7 \\
\midrule
Mortgage-c2 & 58.5 & 128.3 & 63.9 & 43.8 & 513.3$^{*}$ & 529.5$^{*}$ & 401.3 & 58.3 & 497.5$^{*}$ & \textbf{572.5} & 49.9 & 513.3$^{*}$ & 529.5$^{*}$ & 401.3 \\
Mortgage-c30 & 11.3 & 129.1$^{*}$ & 14.6 & 6.5 & 493.9$^{*}$ & \textbf{505.5} & 94.3 & 13.5 & 298.5$^{*}$ & 413.9$^{*}$ & 38.3 & 493.9$^{*}$ & \textbf{505.5} & 94.3 \\
enwik9 & 6.8 & 52.9 & 7.6 & 5.7 & 61.4 & \textbf{420.7} & 66.4 & 7.7 & 22.8 & 48.3 & 44.7 & 61.4 & \textbf{420.7} & 66.4 \\
\midrule
msg\_bt & 7.3 & 168.2$^{*}$ & 8.3 & 7.2 & 295.7$^{*}$ & \textbf{547.5} & 98.4 & 6.7 & 123.8$^{*}$ & 176.1$^{*}$ & 63.3 & 295.7$^{*}$ & \textbf{547.5} & 98.4 \\
num\_brain & 6.0 & 356.9$^{*}$ & 6.9 & 12.5 & 355.3$^{*}$ & \textbf{437.7} & 75.8 & 4.9 & 246.1$^{*}$ & 151.3$^{*}$ & 56.0 & 355.3$^{*}$ & \textbf{437.7} & 75.8 \\
num\_control & 3.5 & 81.7$^{*}$ & 4.2 & 2.8 & 175.0$^{*}$ & \textbf{243.9} & 67.3 & 3.6 & 53.1 & 124.6$^{*}$ & 51.8 & 175.0$^{*}$ & \textbf{243.9} & 67.3 \\
rsim & 2.3 & 46.4$^{*}$ & 2.8 & 2.6 & \textbf{215.0} & 206.2$^{*}$ & 22.0 & 2.7 & 91.5$^{*}$ & 83.4$^{*}$ & 37.6$^{*}$ & \textbf{215.0} & 206.2$^{*}$ & 22.0 \\
astro\_mhd & 17.2 & 76.3 & 19.3 & 10.0 & \textbf{580.5} & 482.7$^{*}$ & 125.0 & 18.2 & 422.9$^{*}$ & 437.5$^{*}$ & 49.3 & \textbf{580.5} & 482.7$^{*}$ & 125.0 \\
astro\_pt & 26.5 & 393.4$^{*}$ & 35.8 & 36.3 & 387.0$^{*}$ & \textbf{419.2} & 177.5 & 23.8 & 352.7$^{*}$ & 374.2$^{*}$ & 75.3 & 387.0$^{*}$ & \textbf{419.2} & 177.5 \\
miranda3d & 51.6 & 326.0$^{*}$ & --- & 45.9 & 387.8$^{*}$ & \textbf{500.4} & 305.7 & 51.4 & --- & 400.7$^{*}$ & --- & 387.8$^{*}$ & \textbf{500.4} & 305.7 \\
turbulence & 3.0 & 476.4$^{*}$ & 3.4 & 6.6 & 406.2$^{*}$ & \textbf{511.1} & 37.2 & 2.9 & 195.9$^{*}$ & 76.2$^{*}$ & 48.1$^{*}$ & 406.2$^{*}$ & \textbf{511.1} & 37.2 \\
wave & 6.9 & 191.8$^{*}$ & 7.7 & 5.8 & 312.9$^{*}$ & \textbf{419.4} & 129.0 & 7.1 & 116.5 & 288.1$^{*}$ & 73.1 & 312.9$^{*}$ & \textbf{419.4} & 129.0 \\
h3d\_temp & 3.0 & 106.2$^{*}$ & 4.0 & 3.7 & 269.8$^{*}$ & \textbf{276.2} & 47.4 & 3.2 & 157.4$^{*}$ & 104.0$^{*}$ & 44.6 & 269.8$^{*}$ & \textbf{276.2} & 47.4 \\
citytemp & 0.0 & 1.8 & 0.1 & 0.0 & 4.2$^{*}$ & \textbf{57.7} & 2.5 & 0.1 & 1.0 & 1.9 & 2.2 & 4.2$^{*}$ & \textbf{57.7} & 2.5 \\
ts\_gas & 1.2 & 37.6 & 1.5 & 1.1 & 41.9 & \textbf{240.3} & 43.8 & 1.4 & 16.1 & 32.1 & 34.1 & 41.9 & \textbf{240.3} & 43.8 \\
phone\_gyro & 2.2 & 52.1 & 2.6 & 2.0 & 61.7$^{*}$ & \textbf{282.4} & 58.6 & 2.7 & 20.4 & 50.3 & 35.8 & 61.7$^{*}$ & \textbf{282.4} & 58.6 \\
wesad\_chest & 1.7 & 43.4 & 2.2 & 1.6 & 46.3 & \textbf{416.5} & 52.7 & 2.2 & 19.3 & 39.6 & 41.7 & 46.3 & \textbf{416.5} & 52.7 \\
jane\_street & 38.7 & 347.6$^{*}$ & 44.3 & 40.8 & 409.4$^{*}$ & \textbf{445.8} & 183.0 & 41.8 & 342.9$^{*}$ & 347.7$^{*}$ & 79.2 & 409.4$^{*}$ & \textbf{445.8} & 183.0 \\
nyc\_taxi & 4.2 & 45.9 & 4.9 & 3.7 & 46.2 & \textbf{406.3} & 64.6 & 5.0 & 19.4 & 39.5 & 38.9 & 46.2 & \textbf{406.3} & 64.6 \\
spain\_gas & 5.8 & 65.1 & 6.9 & 5.3 & 60.2 & \textbf{250.7} & 71.6 & 7.0 & 26.6 & 55.1 & 45.5 & 60.2 & \textbf{250.7} & 71.6 \\
solar\_wind & 2.9 & 40.3 & 3.2 & 2.5 & 58.7$^{*}$ & \textbf{423.7} & 52.6 & 3.2 & 20.8 & 66.8$^{*}$ & 38.5 & 58.7$^{*}$ & \textbf{423.7} & 52.6 \\
acs\_wht & 6.8 & 86.9 & 9.8 & 9.1 & 312.3$^{*}$ & \textbf{468.7} & 105.9 & 7.4 & 192.7$^{*}$ & 233.2$^{*}$ & 52.8 & 312.3$^{*}$ & \textbf{468.7} & 105.9 \\
hdr\_night & 2.0 & 30.4 & 2.5 & 1.9 & 30.1 & \textbf{633.7} & 41.1 & 2.4 & 12.4 & 26.7 & 35.3 & 30.1 & \textbf{633.7} & 41.1 \\
hdr\_palermo & 2.8 & 33.0 & 3.6 & 2.8 & 26.7 & \textbf{419.3} & 44.9 & 3.6 & 12.7 & 26.6 & 33.8 & 26.7 & \textbf{419.3} & 44.9 \\
hst\_uvis & 3.5 & 51.0$^{*}$ & 4.5 & 4.1 & \textbf{298.1} & 240.3$^{*}$ & 23.8 & 3.8 & 166.0$^{*}$ & 120.6$^{*}$ & 40.7$^{*}$ & \textbf{298.1} & 240.3$^{*}$ & 23.8 \\
hst\_ir & 0.8 & 12.9$^{*}$ & 1.0 & 0.9 & \textbf{131.2} & 83.7$^{*}$ & 8.2 & 0.9 & 40.9$^{*}$ & 28.8$^{*}$ & 11.3$^{*}$ & \textbf{131.2} & 83.7$^{*}$ & 8.2 \\
spitzer & 5.6 & 71.8 & 7.3 & 5.3 & \textbf{305.0} & 303.4$^{*}$ & 81.0 & 6.2 & 185.1$^{*}$ & 178.0$^{*}$ & 49.1 & \textbf{305.0} & 303.4$^{*}$ & 81.0 \\
g24\_78 & 38.3 & \textbf{437.9} & 46.9 & 44.6 & 392.6$^{*}$ & 420.5$^{*}$ & 213.8 & 35.5 & 389.9$^{*}$ & 419.1$^{*}$ & 79.1 & 392.6$^{*}$ & 420.5$^{*}$ & 213.8 \\
jw\_mirimage & 4.7 & 338.2$^{*}$ & 6.4 & 6.9 & 359.3$^{*}$ & \textbf{413.5} & 86.1 & 5.4 & 231.7$^{*}$ & 175.6$^{*}$ & 65.1 & 359.3$^{*}$ & \textbf{413.5} & 86.1 \\
tpch\_order & 0.8 & 21.3 & 0.9 & 0.7 & 47.6$^{*}$ & \textbf{546.7} & 33.5 & 0.9 & 13.3 & 39.4$^{*}$ & 22.5 & 47.6$^{*}$ & \textbf{546.7} & 33.5 \\
tpcxbb\_store & 4.8 & 46.2 & 5.6 & 4.3 & 47.9 & \textbf{420.8} & 68.5 & 5.7 & 20.9 & 48.0 & 41.1 & 47.9 & \textbf{420.8} & 68.5 \\
tpcxbb\_web & 6.0 & 46.3 & 7.0 & 5.3 & 48.1 & \textbf{420.5} & 70.9 & 7.1 & 21.1 & 51.7 & 40.5 & 48.1 & \textbf{420.5} & 70.9 \\
tpch\_line & 4.8 & 49.7 & 6.5 & 4.9 & 40.2 & \textbf{420.0} & 64.5 & 6.6 & 20.2 & 39.8 & 42.2 & 40.2 & \textbf{420.0} & 64.5 \\
tpcds\_cat & 1.9 & 64.0$^{*}$ & 2.2 & 1.9 & 65.6$^{*}$ & \textbf{420.1} & 56.6 & 2.2 & 40.9 & 107.4$^{*}$ & 51.8 & 65.6$^{*}$ & \textbf{420.1} & 56.6 \\
tpcds\_store & 2.1 & 64.5$^{*}$ & 2.6 & 2.1 & 57.7$^{*}$ & \textbf{421.5} & 55.8 & 2.6 & 31.8 & 97.3$^{*}$ & 53.5 & 57.7$^{*}$ & \textbf{421.5} & 55.8 \\
tpcds\_web & 1.0 & 34.5$^{*}$ & 1.1 & 1.0 & 63.3$^{*}$ & \textbf{583.2} & 31.3 & 1.1 & 24.0 & 57.4$^{*}$ & 30.3 & 63.3$^{*}$ & \textbf{583.2} & 31.3 \\
\bottomrule
\end{tabular}%
}
\caption{Per-dataset decompression throughput (GB/s) for GPU LZ4 on an NVIDIA H100 (median of 10 runs) across all 42 datasets, under both prompt formulations: P1 and P2. Methods: Open=OpenEvolve, Ada=AdaEvolve, EvoX, STES=SimpleTES, and our two \textsc{Marco} kernels K1/K2 (identical across prompts). \textbf{Bold} marks the best value for each dataset across both prompts. `---' marks a round-trip failure (32-bit size-field overflow at the single $\geq$4\,GiB dataset, miranda3d), matching the failure detailed in Section 5.3. A superscript $^{*}$ marks method values that beat the nvCOMP baseline; nvCOMP is the measurement with P1 run, shown identically under both prompts.}
\label{tab:cmp-decompress}
\end{table*}

% ===== compression ratio (P1 vs P2, auto-generated) =====

\begin{table*}[!t]
\centering
\footnotesize
\setlength{\tabcolsep}{4pt}
\resizebox{\ifdim\width>\textwidth\textwidth\else\width\fi}{!}{%
\begin{tabular}{l|rrrrrrr|rrrrrrr}
\toprule
& \multicolumn{7}{c}{\textbf{P1}} & \multicolumn{7}{c}{\textbf{P2}} \\
\cmidrule(lr){2-8}\cmidrule(lr){9-15}
Dataset & Open & Ada & EvoX & STES & K1 & K2 & nvCOMP & Open & Ada & EvoX & STES & K1 & K2 & nvCOMP \\
\midrule
Random & 1 & 1 & 1 & 1 & 1 & 1 & 1 & 1 & 1 & 1 & 1 & 1 & 1 & 1 \\
Zeros & 238.31$^{*}$ & 238.31$^{*}$ & \textbf{241.83} & \textbf{241.83} & 237.45$^{*}$ & 237.45$^{*}$ & 227.55 & \textbf{241.83} & \textbf{241.83} & \textbf{241.83} & 238.31$^{*}$ & 237.45$^{*}$ & 237.45$^{*}$ & 227.55 \\
Repetitive & 225.21$^{*}$ & 225.21$^{*}$ & \textbf{228.35} & \textbf{228.35} & 224.44$^{*}$ & 224.44$^{*}$ & 215.58 & \textbf{228.35} & \textbf{228.35} & \textbf{228.35} & 225.21$^{*}$ & 224.44$^{*}$ & 224.44$^{*}$ & 215.58 \\
Mixed & \textbf{1.97} & \textbf{1.97} & \textbf{1.97} & \textbf{1.97} & \textbf{1.97} & 1.96 & \textbf{1.97} & \textbf{1.97} & \textbf{1.97} & 1.96 & \textbf{1.97} & \textbf{1.97} & 1.96 & \textbf{1.97} \\
\midrule
Mortgage-c0 & 38.73$^{*}$ & 38.7$^{*}$ & 38.79$^{*}$ & 38.79$^{*}$ & 38.14 & \textbf{52.02} & 38.41 & 38.79$^{*}$ & 38.79$^{*}$ & 51.95$^{*}$ & 38.7$^{*}$ & 38.14 & \textbf{52.02} & 38.41 \\
USCensus-c8 & \textbf{3.25} & \textbf{3.25} & \textbf{3.25} & \textbf{3.25} & 3.24$^{*}$ & 1.68 & 2.65 & \textbf{3.25} & \textbf{3.25} & \textbf{3.25} & \textbf{3.25} & 3.24$^{*}$ & 1.68 & 2.65 \\
\midrule
Mortgage-c2 & 105.03$^{*}$ & 105.09$^{*}$ & \textbf{105.77} & \textbf{105.77} & 105.07$^{*}$ & 86.63 & 89.65 & \textbf{105.77} & \textbf{105.77} & 105.71$^{*}$ & 105.09$^{*}$ & 105.07$^{*}$ & 86.63 & 89.65 \\
Mortgage-c30 & 68.12$^{*}$ & 68.12$^{*}$ & 68.4$^{*}$ & 68.4$^{*}$ & 66.67$^{*}$ & \textbf{76.97} & 44.67 & 68.4$^{*}$ & 68.4$^{*}$ & 68.4$^{*}$ & 68.11$^{*}$ & 66.67$^{*}$ & \textbf{76.97} & 44.67 \\
enwik9 & 1.88$^{*}$ & \textbf{1.94} & \textbf{1.94} & \textbf{1.94} & 1.73 & 1.11 & 1.85 & \textbf{1.94} & \textbf{1.94} & 1.87$^{*}$ & \textbf{1.94} & 1.73 & 1.11 & 1.85 \\
msg\_bt & \textbf{1.1} & \textbf{1.1} & \textbf{1.1} & \textbf{1.1} & \textbf{1.1} & \textbf{1.1} & 1.06 & \textbf{1.1} & \textbf{1.1} & \textbf{1.1} & \textbf{1.1} & \textbf{1.1} & \textbf{1.1} & 1.06 \\
\midrule
num\_brain & 1 & 1 & 1 & 1 & 1 & 1 & 1 & 1 & 1 & 1 & 1 & 1 & 1 & 1 \\
num\_control & 1 & 1 & 1 & 1 & 1 & 1 & \textbf{1.01} & 1 & 1 & 1 & 1 & 1 & 1 & \textbf{1.01} \\
rsim & 1.3 & 1.3 & 1.3 & 1.3 & 1.3 & 1.3 & \textbf{1.31} & 1.3 & 1.3 & 1.3 & 1.3 & 1.3 & 1.3 & \textbf{1.31} \\
astro\_mhd & 24.5$^{*}$ & \textbf{24.7} & \textbf{24.7} & \textbf{24.7} & 24.6$^{*}$ & 23.4$^{*}$ & 22.67 & \textbf{24.7} & \textbf{24.7} & 24.4$^{*}$ & \textbf{24.7} & 24.6$^{*}$ & 23.4$^{*}$ & 22.67 \\
astro\_pt & 1 & 1 & 1 & 1 & 1 & 1 & 1 & 1 & 1 & 1 & 1 & 1 & 1 & 1 \\
miranda3d & 1 & 1 & --- & 1 & 1 & 1 & \textbf{1.02} & 1 & --- & 1 & --- & 1 & 1 & \textbf{1.02} \\
turbulence & 1 & 1 & 1 & 1 & 1 & 1 & 1 & 1 & 1 & 1 & 1 & 1 & 1 & 1 \\
wave & 1 & 1 & 1 & 1 & 1 & 1 & \textbf{1.03} & 1 & 1 & 1 & 1 & 1 & 1 & \textbf{1.03} \\
h3d\_temp & 1 & 1 & 1 & 1 & 1 & 1 & 1 & 1 & 1 & 1 & 1 & 1 & 1 & 1 \\
citytemp & \textbf{1.5} & \textbf{1.5} & \textbf{1.5} & \textbf{1.5} & 1.4$^{*}$ & 1 & 1.37 & \textbf{1.5} & \textbf{1.5} & \textbf{1.5} & \textbf{1.5} & 1.4$^{*}$ & 1 & 1.37 \\
ts\_gas & \textbf{1.6} & \textbf{1.6} & \textbf{1.6} & \textbf{1.6} & 1.5 & 1.2 & 1.56 & \textbf{1.6} & \textbf{1.6} & 1.5 & \textbf{1.6} & 1.5 & 1.2 & 1.56 \\
phone\_gyro & 1.7 & 1.8 & 1.8 & 1.8 & 1.4 & 1 & \textbf{1.81} & 1.8 & 1.8 & 1.5 & 1.8 & 1.4 & 1 & \textbf{1.81} \\
wesad\_chest & \textbf{2.2} & \textbf{2.2} & \textbf{2.2} & \textbf{2.2} & 2 & 1 & 2.13 & \textbf{2.2} & \textbf{2.2} & \textbf{2.2} & \textbf{2.2} & 2 & 1 & 2.13 \\
jane\_street & 1 & 1 & 1 & 1 & 1 & 1 & \textbf{1.04} & 1 & 1 & 1 & 1 & 1 & 1 & \textbf{1.04} \\
nyc\_taxi & \textbf{1.9} & \textbf{1.9} & \textbf{1.9} & \textbf{1.9} & 1.8 & 1 & 1.84 & \textbf{1.9} & \textbf{1.9} & 1.8 & \textbf{1.9} & 1.8 & 1 & 1.84 \\
spain\_gas & \textbf{3.4} & \textbf{3.4} & \textbf{3.4} & \textbf{3.4} & 3.1$^{*}$ & 1.4 & 2.89 & \textbf{3.4} & \textbf{3.4} & 3.3$^{*}$ & \textbf{3.4} & 3.1$^{*}$ & 1.4 & 2.89 \\
solar\_wind & 1.1 & \textbf{1.2} & \textbf{1.2} & \textbf{1.2} & 1.1 & 1 & 1.17 & \textbf{1.2} & \textbf{1.2} & 1.1 & \textbf{1.2} & 1.1 & 1 & 1.17 \\
acs\_wht & \textbf{1.2} & \textbf{1.2} & \textbf{1.2} & \textbf{1.2} & \textbf{1.2} & \textbf{1.2} & 1.16 & \textbf{1.2} & \textbf{1.2} & \textbf{1.2} & \textbf{1.2} & \textbf{1.2} & \textbf{1.2} & 1.16 \\
hdr\_night & \textbf{1.5} & \textbf{1.5} & \textbf{1.5} & \textbf{1.5} & \textbf{1.5} & 1 & 1.4 & \textbf{1.5} & \textbf{1.5} & \textbf{1.5} & \textbf{1.5} & \textbf{1.5} & 1 & 1.4 \\
hdr\_palermo & \textbf{1.5} & \textbf{1.5} & \textbf{1.5} & \textbf{1.5} & \textbf{1.5} & 1 & 1.42 & \textbf{1.5} & \textbf{1.5} & \textbf{1.5} & \textbf{1.5} & \textbf{1.5} & 1 & 1.42 \\
hst\_uvis & \textbf{1.6} & \textbf{1.6} & \textbf{1.6} & \textbf{1.6} & \textbf{1.6} & \textbf{1.6} & 1.54 & \textbf{1.6} & \textbf{1.6} & \textbf{1.6} & \textbf{1.6} & \textbf{1.6} & \textbf{1.6} & 1.54 \\
hst\_ir & \textbf{1.5} & \textbf{1.5} & \textbf{1.5} & \textbf{1.5} & \textbf{1.5} & \textbf{1.5} & 1.49 & \textbf{1.5} & \textbf{1.5} & \textbf{1.5} & \textbf{1.5} & \textbf{1.5} & \textbf{1.5} & 1.49 \\
spitzer & 1.2 & 1.2 & 1.2 & 1.2 & 1.2 & 1.2 & \textbf{1.23} & 1.2 & 1.2 & 1.2 & 1.2 & 1.2 & 1.2 & \textbf{1.23} \\
g24\_78 & 1 & 1 & 1 & 1 & 1 & 1 & 1 & 1 & 1 & 1 & 1 & 1 & 1 & 1 \\
jw\_mirimage & 1 & 1 & 1 & 1 & 1 & 1 & 1 & 1 & 1 & 1 & 1 & 1 & 1 & 1 \\
tpch\_order & 1.4 & \textbf{1.5} & \textbf{1.5} & \textbf{1.5} & 1.3 & 1 & \textbf{1.5} & \textbf{1.5} & \textbf{1.5} & 1.1 & \textbf{1.5} & 1.3 & 1 & \textbf{1.5} \\
tpcxbb\_store & 1.7 & 1.7 & 1.7 & 1.7 & 1.6 & 1 & \textbf{1.73} & 1.7 & 1.7 & 1.5 & 1.7 & 1.6 & 1 & \textbf{1.73} \\
tpcxbb\_web & 1.6 & \textbf{1.7} & \textbf{1.7} & \textbf{1.7} & 1.6 & 1 & 1.69 & \textbf{1.7} & \textbf{1.7} & 1.4 & \textbf{1.7} & 1.6 & 1 & 1.69 \\
tpch\_line & 1.4 & 1.5 & 1.5 & 1.5 & 1.4 & 1 & \textbf{1.51} & 1.5 & 1.5 & 1.4 & 1.5 & 1.4 & 1 & \textbf{1.51} \\
tpcds\_cat & 1 & \textbf{1.1} & 1 & \textbf{1.1} & 1 & 1 & 1.06 & \textbf{1.1} & \textbf{1.1} & 1 & \textbf{1.1} & 1 & 1 & 1.06 \\
tpcds\_store & 1.1 & 1.1 & 1.1 & 1.1 & 1.1 & 1 & \textbf{1.13} & 1.1 & 1.1 & 1.1 & 1.1 & 1.1 & 1 & \textbf{1.13} \\
tpcds\_web & 1 & \textbf{1.1} & 1 & \textbf{1.1} & 1 & 1 & 1.06 & \textbf{1.1} & \textbf{1.1} & 1 & \textbf{1.1} & 1 & 1 & 1.06 \\
\bottomrule
\end{tabular}%
}
\caption{Per-dataset compression ratio for GPU LZ4 on an NVIDIA H100 (median of 10 runs) across all 42 datasets, under both prompt formulations: P1 and P2. Methods: Open=OpenEvolve, Ada=AdaEvolve, EvoX, STES=SimpleTES, and our two \textsc{Marco} kernels K1/K2 (identical across prompts). \textbf{Bold} marks the best value for each dataset across both prompts. `---' marks a round-trip failure (32-bit size-field overflow at the single $\geq$4\,GiB dataset, miranda3d), matching the failure detailed in Section 5.3. A superscript $^{*}$ marks method values that beat the nvCOMP baseline; nvCOMP is the measurement with P1 run, shown identically under both prompts.}
\label{tab:cmp-ratio}
\end{table*}